\documentclass[letterpaper]{article}
\usepackage[preprint]{aaai2027}
\usepackage[hyphens]{url}
\usepackage{graphicx}
\usepackage{natbib}
\usepackage{caption}
\usepackage{booktabs}
\usepackage{amsmath}
\usepackage{tikz}
\usetikzlibrary{positioning,arrows.meta}
\definecolor{vizblue}{HTML}{2A78D6}
\definecolor{vizorange}{HTML}{EB6834}
\definecolor{oiblue}{HTML}{0072B2}
\definecolor{oiorange}{HTML}{E69F00}
\definecolor{oigreen}{HTML}{009E73}
\definecolor{oipink}{HTML}{CC79A7}
\newcommand{\irr}{IRR}  
\newcommand{\sps}{SPS}  
\newcommand{\repourl}[1]{\mbox{%
  \pdfstartlink attr{/Border [0 0 0]} user{/Subtype /Link /A << /S /URI /URI (#1) >>}%
  \url{#1}\pdfendlink}}
\newcommand{\teaserimg}[3]{\IfFileExists{figs/#1}{\includegraphics[width=#2,height=#3,keepaspectratio]{figs/#1}}{\textcolor{black!12}{\rule{#2}{#3}}}}

\ifdefined\pdfinfoomitdate \pdfinfoomitdate=1 \fi
\ifdefined\pdftrailerid \pdftrailerid{} \fi
\ifdefined\pdfsuppressptexinfo \pdfsuppressptexinfo=-1 \fi

\title{Beyond the Top-K: Iterative Retrieval Refinement\\ Lets a Weak Retriever Identify Products}
\author{
Siqi Du\textsuperscript{1},
Zhiyuan Peng\textsuperscript{2},
Yuwen Zhang\textsuperscript{3},
Wen Shi\textsuperscript{4},
Guanchu Wu\textsuperscript{5},
Bing Xue\textsuperscript{6}
}

\affiliations{
\textsuperscript{1}Harvard University,
\textsuperscript{2}Santa Clara University,
\textsuperscript{3}Stanford University\\
\textsuperscript{4}Harvard Medical School,
\textsuperscript{5}University of California, Los Angeles,
\textsuperscript{6}Washington University in St. Louis
}

\begin{document}

\maketitle

\begin{abstract}
Identifying which catalog product appears in a real-world photo is often approached by retrieving the $K$ most similar catalog items and asking a vision-language model (VLM) to pick one, so accuracy cannot exceed the retriever's recall@$K$. We propose \emph{Iterative Retrieval Refinement} (\irr{}), a training-free loop in which the VLM's decisions set the scope of the next retrieval. Following a label hierarchy of the catalog from coarse to fine, each iteration retrieves within the current scope, the VLM chooses among the labels of the retrieved items, and the full catalog of the kept labels becomes the next scope, until the VLM picks the product.
Each iteration keeps every option within a log-probability margin of the most likely one, with the margins chosen jointly on calibration data.
With an off-the-shelf 8B VLM and a CLIP retriever, \irr{} raises accuracy over single-pass selection from 28.8\% to 55.7\% on Amazon customer photos and from 40.1\% to 50.7\% on RP2K shelf images. This exceeds both the top-15 coverage that bounds any single-pass selector and the accuracy of a single-pass 32B selector.
The gain is a recall gain: on Amazon with CLIP, the final list of at most 15 candidates contains the correct product more often than the global top 50 (74.7\% vs.\ 51.8\%), and neither a longer list, query expansion, a retriever-chosen group, nor a larger selector matches its accuracy.
A decomposition into recovery on the queries the retriever misses and loss on those it covers shows why:
\irr{} loses at most 8.5 points on covered queries, so its break-even coverage (77--91\%), at which \irr{} and single-pass selection would be equally accurate, lies above the coverage of all four settings (34--75\%);
the gain is largest far below it (+26.8 points at 34\% coverage) and smallest near it (+2.7 points at 75\%).
\end{abstract}

\section{Introduction}

Many applications need to know \emph{which catalog item} appears in a photo, such as linking customer review photos to product listings or auditing retail shelves; catalogs are large and fine-grained, and query photos often look very different from studio images.

\begin{figure*}[t]
\centering
\begin{tikzpicture}[
  font=\scriptsize,
  >={Stealth[length=4pt]},
  thumb/.style={draw=black!25, inner sep=0.5pt, minimum width=0.95cm, minimum height=0.95cm},
  thcap/.style={font=\scriptsize, inner sep=1pt, anchor=north, text=black!70},
  chip/.style={draw, rounded corners=2pt, fill=blue!7, align=center, text width=1.75cm, minimum height=0.95cm, inner sep=2pt},
  ttl/.style={anchor=west, inner sep=0pt, font=\footnotesize},
  res/.style={anchor=west, text width=3.35cm, align=left, execute at begin node={\hyphenpenalty=10000\exhyphenpenalty=10000}},
  flow/.style={->, thick},
  bad/.style={draw=red!70!black, line width=1.2pt},
  good/.style={draw=green!45!black, line width=1.2pt}
]
\node[font=\footnotesize, anchor=south, inner sep=1pt] at (1.15,1.85) {Query: customer photos};
\node[inner sep=0.5pt, draw=black!25] (qa) at (1.15,0.85) {\teaserimg{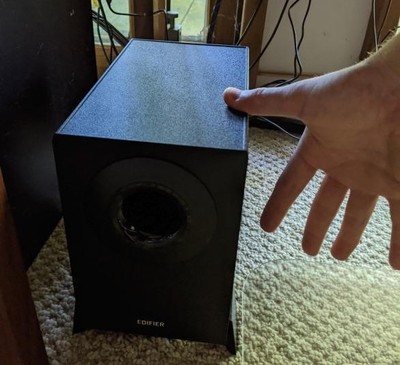}{2.1cm}{1.75cm}};
\node[inner sep=0.5pt, draw=black!25] (qb) at (1.15,-1.25) {\teaserimg{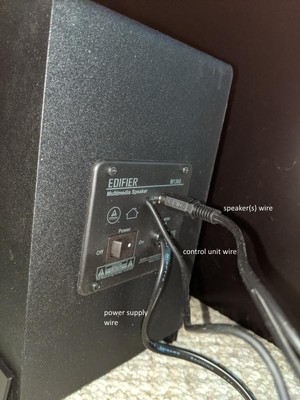}{2.1cm}{1.75cm}};
\draw[black!35, dashed] (2.7,-0.2) -- (17.0,-0.2);
\node[ttl] at (2.85,1.85) {\textbf{(a) Existing: retrieve-then-select (single pass)}: the VLM picks from the global top 15};
\foreach \x/\f/\c in {3.5/c_techplay/TechPlay, 5.0/c_cyber/Cyber Acoustics, 6.5/c_edifier_d12/Edifier D12} {
  \node[thumb] at (\x,0.85) {\teaserimg{\f.jpg}{0.9cm}{0.9cm}};
  \node[thcap] at (\x,0.3) {\c};
}
\node at (7.55,0.85) {\ldots};
\draw[flow] (2.4,0.85) -- (2.85,0.85);
\draw[flow] (8.0,0.85) -- node[above, font=\scriptsize] {VLM picks one} (12.35,0.85);
\node[thumb, bad] (ra) at (12.9,0.85) {\teaserimg{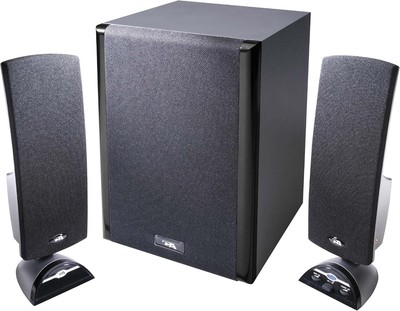}{0.9cm}{0.9cm}};
\draw[line width=1.4pt, red!70!black] ([shift={(-0.12,-0.12)}]ra.north east) -- ++(0.24,0.24) ([shift={(-0.12,0.12)}]ra.north east) -- ++(0.24,-0.24);
\node[res] at (13.5,0.85) {\textbf{Wrong}: Cyber Acoustics CA-3488. The Edifier M1360 is not even in the top 100.};
\node[ttl] at (2.85,-0.45) {\textbf{(b) \irr{} (ours)}: the VLM's answers decide where the retriever searches next};
\node[chip] (c1) at (3.8,-1.4) {Which type?\\\textbf{computer speaker}};
\node[chip] (c2) at (6.0,-1.4) {Which brand?\\\textbf{Edifier}};
\foreach \x/\f/\c in {7.75/c_edifier_d12/D12, 8.8/e_m3200/M3200, 10.9/e_r980t/R980T} {
  \node[thumb] at (\x,-1.4) {\teaserimg{\f.jpg}{0.9cm}{0.9cm}};
  \node[thcap] at (\x,-1.95) {\c};
}
\node[thumb, good] (g) at (9.85,-1.4) {\teaserimg{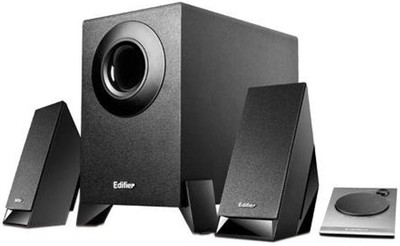}{0.9cm}{0.9cm}};
\node[thcap] at (9.85,-1.97) {M1360};
\node at (11.55,-1.4) {\ldots};
\node[font=\scriptsize, text=black!70, anchor=south, inner sep=1pt] at (9.6,-0.9) {all 9 Edifier computer speakers};
\draw[flow] (2.4,-1.4) -- (c1);
\draw[flow] (c1) -- (c2);
\draw[flow] (c2) -- (7.22,-1.4);
\draw[flow] (11.8,-1.4) -- node[above, font=\scriptsize, align=center, inner sep=1pt] {VLM\\picks} (12.35,-1.4);
\node[thumb, good] (rb) at (12.9,-1.4) {\teaserimg{e_m1360.jpg}{0.9cm}{0.9cm}};
\draw[line width=1.4pt, green!45!black] ([shift={(-0.14,0.0)}]rb.north east) -- ++(0.1,-0.12) -- ++(0.2,0.3);
\node[res] at (13.5,-1.4) {\textbf{Correct}: Edifier M1360, found by searching all Edifier computer speakers.};
\end{tikzpicture}
\caption{A real-world query from the Amazon Reviews 2023 (Electronics) dataset. (a) The single-pass retrieval list generated by the CLIP retriever includes an Edifier speaker, but not the exact target model, M1360. (b) \irr{} iteratively infers the product type and then the brand, using options surfaced by the previous retrieval step. This progressively narrows the search to Edifier computer speakers and ultimately retrieves the exact M1360 model. In this setting, 94\% of the products that only \irr{} gets right fall outside the single-pass top 15 (RQ2). Product images are sourced from the Amazon catalog and customer reviews.}
\label{fig:teaser}
\end{figure*}
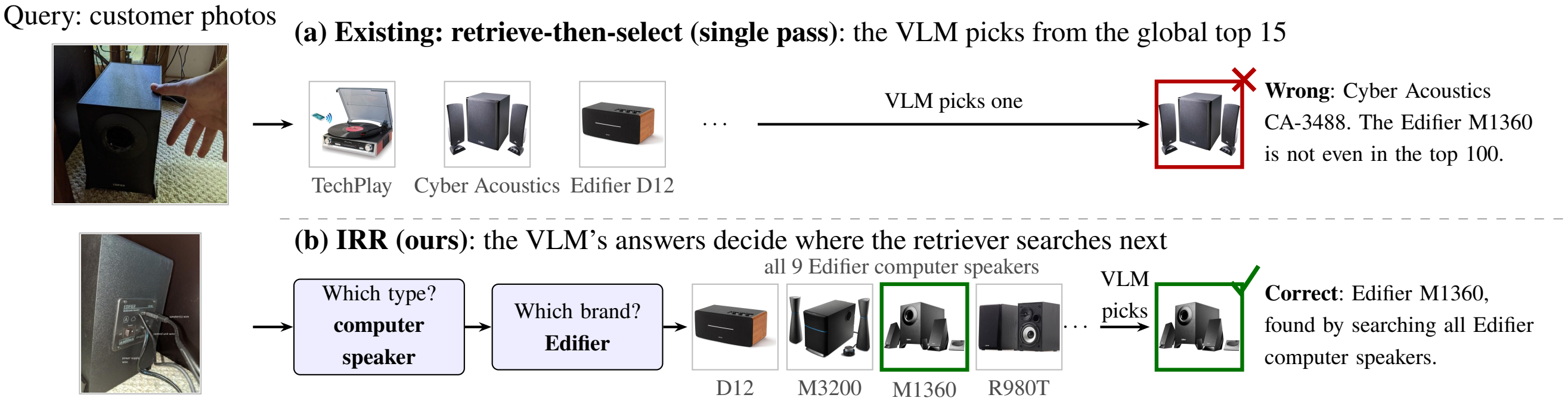

A strong training-free recipe is retrieval-augmented recognition \cite{liu2024rar}:
a retriever returns the top-$K$ catalog items and a VLM chooses among them in a single pass. But the VLM can only choose
from what the retriever returns.
On Amazon customer photos, the correct base product (the product up to color and capacity variants, e.g., any color of the same headphones) is in the DINOv2 top 15 for only 43.6\% of test products (34.2\% with CLIP), so single-pass selection fails on the rest before the VLM is asked anything; re-ranking the list cannot help, and a longer list helps only partly (RQ2).

We propose Iterative Retrieval Refinement (\irr{}), which is inspired by how one browses a catalog: recognize something coarse first, then keep looking \emph{within the full catalog} of what was recognized. \irr{} is a loop over the levels of the catalog's label hierarchy. Each iteration retrieves within the current scope, the VLM decides among the labels of the retrieved items at the next level, and the full catalog of the kept labels becomes the scope of the next retrieval; the last iteration picks the product (Figure~\ref{fig:teaser}). Since each retrieval searches the full catalog of its scope, items missed by the global top-$K$ can re-enter.
On our catalogs the hierarchy is product type, brand, and product: the brand is often legible from logos and packaging, and the product is then sought within the full catalog of that (type, brand) group.

At each decision, \irr{} also keeps every option whose log-probability is within a margin of the answer's, with margins chosen on calibration data.

Our main finding is conditional: \irr{} helps a lot when the retriever is weak and little when it is strong. Its gain over single-pass selection ranges from 26.8 points (Amazon with CLIP, 34\% coverage) to 2.7 points (RP2K with DINOv2, 75\% coverage), and with \irr{} the choice of retriever matters less:
DINOv2's lead over CLIP falls from 6.7 points to none on Amazon (CLIP is 1.5 points ahead, $p = 0.30$) and from 17.5 to 9.6 points on RP2K.
Our contributions are as follows:
\begin{itemize}

\item \textbf{Iterative retrieval refinement.} A training-free loop in which the VLM's decision at each level of a catalog hierarchy sets the scope of the next retrieval, instead of re-ranking a fixed list (Section~\ref{sec:method}). Instantiated with type, brand, and product and an 8B VLM,
it exceeds the single-pass ceiling (the top-15 coverage that bounds any single-pass selector; Equation~\ref{eq:ceiling}) in the three settings with low coverage (34\%, 44\%, and 48\%) and
beats a 32B selector with the CLIP retriever on both datasets (RQ1).
The gain is a recall gain: in the three low-coverage settings, 89--94\% of the products only \irr{} identifies lie outside the single-pass top 15, and query expansion or a retriever-chosen group recovers little of it (RQ2).

\item \textbf{Calibrated soft retention.} Each iteration keeps every option within a log-probability margin of the most likely one, with the margins chosen jointly for end-to-end coverage.
It beats keeping only the VLM's answered option in each iteration in three of the four settings (not significantly on Amazon + DINOv2; Appendix~\ref{app:tests}), and on Amazon + CLIP it is the most accurate retention rule we tested, ahead of five fixed numbers of brands, while keeping fewer groups than the closest one. Its gain comes from the queries on which retention keeps more than one group (25\% on Amazon with CLIP), and the best margin differs across settings, so the margins should be calibrated (RQ3).

\item \textbf{When \irr{} pays off.} We split the gain into the accuracy \irr{} gains on queries whose correct item is outside the single-pass top 15 and the accuracy it loses on the others. This gives a break-even coverage (77--91\%):
in our settings, the further coverage lies below it, the larger the gain (26.8 points at 34\% coverage, 2.7 at 75\%), and near it a single pass over a longer list (top 50) or with a larger VLM (32B) is about as accurate as \irr{} (RQ4).

\item \textbf{A benchmark for identifying products from customer photos.} From Amazon Reviews 2023 we build a benchmark of 4,807 electronics products with catalog images, 16,494 filtered customer photos, a type--brand hierarchy, and base-product labels that merge color and capacity variants.
For code, benchmark annotations, and results, see \repourl{https://github.com/siqi-du77/irr-product-id}.
\end{itemize}

\section{Related Work}

\textbf{Retrieval-augmented and reasoning-guided recognition.} RAR \cite{liu2024rar} retrieves candidates with CLIP \cite{radford2021clip} and asks a multimodal LLM to rank them, in the spirit of retrieval-augmented generation \cite{lewis2020rag}; strong embeddings \cite{ypsilantis2023uned,oquab2024dinov2} improve the retrieval step, as do learned embeddings that match customer photos to shop images \cite{kiapour2015street} or grocery products across domains \cite{tonioni2019hierarchical}, and visual entity recognition retrieves among millions of entities \cite{hu2023oven}. These methods choose from a fixed top-$K$ list. Other systems let reasoning shape retrieval: IRCoT \cite{trivedi2023ircot} and FLARE \cite{jiang2023flare} retrieve again as reasoning or generation proceeds; Think-Then-Embed \cite{cui2026tte} embeds the query together with a generated rationale, changing the query representation; agentic visual RAG searches a flat index turn by turn \cite{shen2026visor} or narrows an already retrieved pool \cite{wang2025vidorag}; AELC \cite{wang2025aelc} searches again when an LLM finds the correct entity missing; and HiKEY \cite{shin2026hikey} narrows from documents to sections by retrieval score. In \irr{}, the VLM's decisions change the retrieval \emph{scope}: at each level of a catalog hierarchy (in our instantiation, type and then (type, brand)), the kept labels select a part of the catalog, much as facets do in faceted search \cite{hearst2006faceted}, and the next retrieval searches all of that part, not only the items already retrieved.

\textbf{Hierarchy, decomposition, and uncertainty.}
Label hierarchies and LLM-generated descriptions aid zero-shot and fine-grained recognition \cite{novack2023chils,menon2023visual}, tree-based retrieval descends a learned tree by beam search, keeping several branches per level \cite{zhu2018tdm},
and decomposing a problem into sub-steps improves LLM reasoning \cite{wei2022cot,zhou2023least}. Committing to one answer per step compounds errors; conformal methods \cite{angelopoulos2021gentle} keep a set of options instead, and Learn-then-Test \cite{angelopoulos2021ltt} selects such parameters with a risk guarantee. We select per-step retention margins jointly for the whole pipeline, add retrieval to decomposition, and show when its cost is worth paying.

\section{Iterative Retrieval Refinement}
\label{sec:method}

\begin{figure*}[t]
\centering
\begin{tikzpicture}[
  font=\scriptsize,
  >={Stealth[length=4pt]},
  box/.style={draw, rounded corners=2pt, align=left, inner sep=2.5pt, minimum height=0.95cm},
  flow/.style={->, thick},
  back/.style={->, very thick, blue!60!black, rounded corners=4pt},
  panel/.style={rounded corners=3pt, line width=0.8pt},
  every node/.append style={execute at begin node={\hyphenpenalty=10000\exhyphenpenalty=10000}}
]
\node[box, text width=1.6cm, fill=black!4, anchor=west] (q) at (0,0) {\textbf{Query} $q$\\scope $\mathcal{S}_0 = \mathcal{C}$};
\node[box, text width=2.8cm, fill=black!4, right=7mm of q] (r) {\textbf{Retrieve in scope}\\$P_j = \mathrm{Top}_K(q;\mathcal{S}_{j-1})$};
\node[box, text width=3.0cm, fill=blue!7, right=7mm of r] (d) {\textbf{VLM decides} among the level-$j$ labels of $P_j$ and NOTA};
\node[box, text width=2.9cm, fill=oigreen!12, right=7mm of d] (k) {\textbf{Soft retention}: keep the options within $\delta_j$ of the answer: $B_j$};
\node[box, text width=2.8cm, fill=vizorange!12, right=7mm of k] (s) {\textbf{Next scope}\\$\mathcal{S}_j = \mathcal{C}(B_j)$: all products of $B_j$};
\node[box, text width=2.9cm, fill=black!4, minimum height=0pt, below=4mm of k] (o) {\textbf{Prediction}: the product answered at $j = D$};
\draw[flow] (q) -- (r);
\draw[flow] (r) -- (d);
\draw[flow] (d) -- (k);
\draw[flow] (k) -- node[above, font=\scriptsize, inner sep=1pt] {$j{<}D$} (s);
\draw[flow] (k) -- node[right, font=\scriptsize] {$j{=}D$} (o);
\draw[back] (s.north) -- ++(0,0.45) coordinate (top) -- (top -| r.north) node[pos=0.5, above, font=\footnotesize, text=blue!60!black] {$j \leftarrow j+1$: next level of the catalog hierarchy} -- (r.north);
\draw[panel, draw=black!30] (0,-2.0) rectangle (4.6,-3.8);
\node[anchor=north west, align=left, inner sep=0pt] at (0.2,-2.15) {\textbf{Our catalogs}: $D = 3$ levels\\[3pt]
  \begin{tabular}{@{}lll@{}}
  $j = 1$ & type & $\delta_1 = \delta_T$ \\
  $j = 2$ & (type, brand) group & $\delta_2 = \delta_B$ \\
  $j = 3$ & product & $\delta_3 = 0$ \\
  \end{tabular}};
\draw[panel, draw=oigreen] (4.85,-2.0) rectangle (10.75,-3.8);
\foreach \i/\h/\c/\l in {0/0.95/oigreen!70/A, 1/0.78/oigreen!70/B, 2/0.60/oigreen!70/C, 3/0.34/black!25/D, 4/0.20/black!25/E, 5/0.10/black!25/F} {
  \fill[\c] ({5.6+0.3*\i},-3.45) rectangle ({5.8+0.3*\i},{-3.45+\h});
  \node[font=\scriptsize, inner sep=1pt, anchor=north] at ({5.7+0.3*\i},-3.45) {\l};
}
\draw[black!60] (5.5,-3.45) -- (7.4,-3.45);
\draw[dashed, black!70] (5.4,-2.95) -- (7.4,-2.95);
\draw[<->, >={Stealth[length=2.5pt]}] (5.4,-2.5) -- (5.4,-2.95) node[midway, left, inner sep=1pt] {$\delta_j$};
\draw[black!40] (5.35,-2.5) -- (5.7,-2.5);
\node[font=\scriptsize, inner sep=1pt, anchor=south] at (5.7,-2.5) {$\hat o$};
\node[anchor=west, text width=3.0cm, align=left] at (7.55,-2.9) {\textbf{Soft retention}: keep every option within $\delta_j$ of the answer $\hat o$ in log-probability (here A--C; Equation~\ref{eq:retain}).};
\draw[panel, draw=vizorange] (11.0,-2.0) rectangle (16.85,-3.8);
\fill[vizorange!25] (11.9,-3.5) rectangle (12.55,-2.35);
\draw[black!50] (11.25,-3.5) rectangle (13.2,-2.35);
\foreach \x in {11.9, 12.55} \draw[black!30] (\x,-3.5) -- (\x,-2.35);
\foreach \p in {(11.4,-2.55),(11.65,-2.7),(11.8,-2.5),(11.45,-3.0),(11.7,-3.15),(11.5,-3.35),
                (12.05,-2.52),(12.35,-2.65),(12.2,-2.9),(12.45,-3.05),(12.02,-3.2),
                (12.7,-2.6),(13.0,-2.5),(12.8,-2.9),(13.1,-3.0),(12.65,-3.3),(12.95,-3.25)}
  \fill[black!55] \p circle (0.035);
\foreach \p in {(11.65,-2.7),(11.8,-2.5),(12.05,-2.52),(13.0,-2.5),(12.8,-2.9)}
  \draw[black!80] \p circle (0.085);
\node[text=vizorange!80!black, inner sep=0pt] at (12.3,-3.33) {$\star$};
\node[font=\scriptsize, inner sep=1pt, anchor=south] at (12.225,-2.35) {$\mathcal{C}(B_j)$};
\node[anchor=west, text width=3.25cm, align=left] at (13.4,-2.9) {\textbf{Scoped re-retrieval}: search \emph{all} products of $B_j$ (shaded), not only the retrieved ones ($\circ$); a correct product missed earlier ($\star$) can re-enter.};
\end{tikzpicture}
\caption{The \irr{} loop. Starting from the whole catalog, each iteration $j$ retrieves the top $K$ within the current scope, lets the VLM choose among the level-$j$ labels of the retrieved products, keeps every option within a margin $\delta_j$ of its answer, and makes the full catalog of the kept options the next scope; at the last level the answer is the prediction. Before the last level the options include ``None of the above'' (NOTA); if it is kept, the VLM names a label from the full list in scope (text only), which is added to $B_j$. With several kept options, their per-option top-$K$ lists are pooled and cut to the top $K$. Bottom: the levels of our catalogs and the two components of the loop. $K = 15$ at every level.}
\label{fig:pipeline}
\end{figure*}
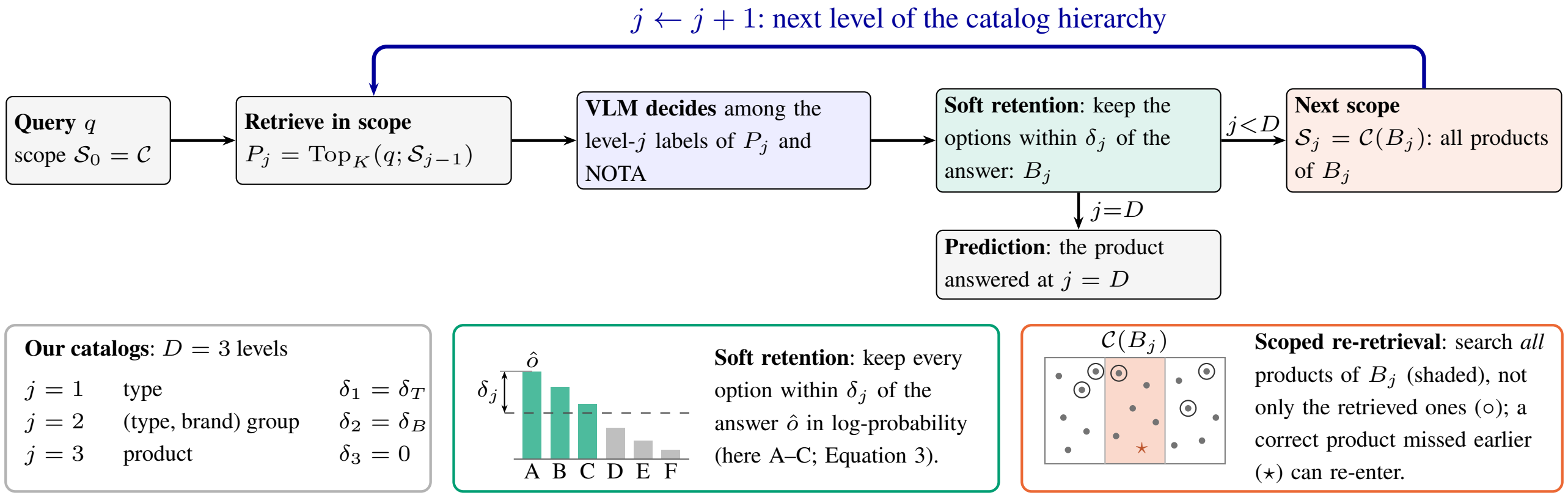

Figure~\ref{fig:pipeline} shows the loop and its two components. Let $\mathcal{C}$ be a catalog of products, each with a title and up to three reference images.
A query is one or more photos of a single product. A retriever embeds the query $q$ and returns $\mathrm{Top}_K(q;\mathcal{S})$, the $K$ products of a set $\mathcal{S} \subseteq \mathcal{C}$ most similar to it. A product's score is the cosine similarity between a query photo and the product's most similar reference image, averaged over the query photos.
Every VLM call is a multiple-choice question: the prompt shows the query photos, then options labeled A, B, C, \ldots, each with a text label (e.g., a product type, brand name, or product title) and one reference image, and asks for the letter of the answer.

\textbf{The ceiling of a single pass (the baseline).} If the VLM picks once from $\mathrm{Top}_K(q;\mathcal{C})$, the $K$ products of the whole catalog most similar to $q$, the answer must be wrong whenever no correct product is in that list, so for any VLM
\begin{equation}
\mathrm{Acc}_{\text{single}} \;\le\; c \;=\; \Pr\big[\,y \in \mathrm{Top}_K(q;\mathcal{C})\,\big],
\label{eq:ceiling}
\end{equation}
where $y$ is the correct product for query $q$ (on Amazon, any product with the same base product counts as correct) and $c$ is the retriever's coverage (recall@$K$), which we call the single-pass ceiling. \irr{} lifts this ceiling by letting the VLM's decisions change the list it finally chooses from.

\subsection{The Refinement Loop}
\label{sec:loop}

\irr{} uses a hierarchy of labels over the catalog: each product $p$ has labels $h_1(p), \ldots, h_D(p)$ ($h$ for hierarchy) from coarse to fine, the last being the product itself ($h_D(p) = p$). For a set $B$ of level-$j$ labels, $\mathcal{C}(B) = \{p \in \mathcal{C} : h_j(p) \in B\}$ is their full catalog (e.g., for $B = \{(\text{computer speaker}, \text{Edifier})\}$, the 9 Edifier computer speakers in Figure~\ref{fig:teaser}).
Starting from $\mathcal{S}_0 = \mathcal{C}$, iteration $j = 1, \ldots, D$ retrieves $P_j = \mathrm{Top}_K(q;\mathcal{S}_{j-1})$ and offers the distinct level-$j$ labels of these products as options. After the VLM answers, soft retention keeps a set $B_j$ of options, whose full catalog $\mathcal{S}_j = \mathcal{C}(B_j)$ becomes the next scope.
Each option is shown with the reference image of its most similar retrieved product, so the retrieved items serve as a visual menu for each decision, and each decision sets where the next retrieval searches. In the last iteration the options are products and only the answer is kept; it is the prediction.

Because the correct label may not appear among the retrieved items,
every iteration before the last also offers ``None of the above''. If it is kept, the VLM is asked again with the full list of level-$j$ labels in the current scope (text only), and the label it names is added to $B_j$.
When several options are kept, we retrieve the $K$ most similar products within each option's catalog, pool these lists, and keep the $K$ most similar overall, which equals $\mathrm{Top}_K$ over the union of their catalogs.

The scope $\mathcal{S}_j$ is the full catalog of the kept options, not the retrieved items that proposed them, so the final candidate list
\begin{equation}
C_{\text{\irr{}}}(q) = P_D = \mathrm{Top}_K(q;\ \mathcal{S}_{D-1})
\label{eq:cands}
\end{equation}
can contain products that $\mathrm{Top}_K(q;\mathcal{C})$ missed.
A hierarchy that only filtered the original list by the chosen labels would remain bounded by $c$. The accuracy of \irr{} is bounded by the recall of $C_{\text{\irr{}}}(q)$ instead (Amazon + CLIP: 74.7\% vs.\ $c = 34.2\%$).

\subsection{Soft Retention}
\label{sec:retain}

Committing to the single answered option in each iteration compounds errors. Let $\mathcal{O}(q)$ be the options of an iteration (including ``None of the above''), $\hat o(q) \in \mathcal{O}(q)$ the option the VLM answers, and $\ell(o \mid q)$ the log-probability the VLM assigns to
the letter of option $o$ when it writes its answer (e.g., after ``Answer:'').
With a margin $\delta \ge 0$, the iteration keeps
\begin{equation}
\hat B_\delta(q) = \big\{\, o \in \mathcal{O}(q) : \ell(\hat o(q) \mid q) - \ell(o \mid q) \le \delta \,\big\},
\label{eq:retain}
\end{equation}
that is, every option at least $e^{-\delta}$ times as likely as the answer.
The answer itself is always kept (its difference is 0), so the set is never empty, and $\delta = 0$ keeps only the answer. Each iteration $j < D$ has its own margin $\delta_j$ (in our catalogs, $\delta_1 = \delta_T$ for types and $\delta_2 = \delta_B$ for brands); the last iteration keeps only the answer ($\delta_D = 0$), which is the prediction.

\textbf{Choosing the margins.} Larger margins keep the correct option more often but let more options compete for the $K$ final slots. We therefore choose the margins jointly for each setting (dataset and retriever) on calibration queries, by the coverage of the final list: how often $C_{\text{\irr{}}}(q)$ (Equation~\ref{eq:cands}) contains a correct item.
For each calibration query, we ask the brand step once for every distinct set of types kept by some $\delta_T$ on the grid and always ask both fallbacks, so the final list for every combination on the grid follows without further VLM calls; as pre-specified, we take the combination with the highest calibration coverage.

\subsection{Instantiation: Type, Brand, Product}
\label{sec:instance}

Our catalogs have $D = 3$ levels: the product type (e.g., headphones, beer), the (type, brand) group, and the product.
At level~1, the \emph{type step} retrieves from the whole catalog and offers types. At level~2, the \emph{brand step} retrieves within the kept types $\hat T(q)$ and offers (type, brand) groups, named by the brand alone when a single type is kept. At level~3, the \emph{final selection} retrieves within the kept groups $\hat G(q)$, and the VLM picks the product from $C_{\text{\irr{}}}(q)$.
We write $\delta_T$ and $\delta_B$ for the type and brand margins. All levels use $K = 15$ (options A--O, each with a reference image, plus ``None of the above'' before the last level), fixed in early development and shared by all methods.

Two rules are specific to this instantiation. If all $K$ products retrieved at level~1 share one type, the type step is skipped and that type is kept; this rarely drops the correct type (at most 6 test queries per setting). The brand step is always asked, because ``None of the above'' can trigger the brand fallback, and a brand named there but missing from the kept types' list is matched against the brands of all types; the matched groups are added.

The margins are selected per setting on 500 calibration queries from the grid $\delta_T \in \{0, 5, 10, 15, 20, 22, 24, 26\}$, $\delta_B \in \{0, 4, \ldots, 20\}$ (ties: fewer kept groups, then smaller margins). The selected $(\delta_T, \delta_B)$ are (20, 20) on RP2K + DINOv2, (22, 12) on RP2K + CLIP, (24, 12) on Amazon + DINOv2, and (20, 8) on Amazon + CLIP. The VLM's letter probabilities are very peaked, so these margins are large, yet few options are kept: on the Amazon + CLIP calibration queries, 1.45 types and 1.55 groups on average. Log-probabilities are read from the 20 most likely tokens (Appendix~\ref{app:prompts}).

\subsection{When Does \irr{} Pay Off?}
Call a query \emph{covered} if its correct item is in the retriever's top $K$, and \emph{uncovered} otherwise; the covered fraction is the coverage $c$ of Equation~\ref{eq:ceiling}. On covered queries, \irr{} can lose $L$ points relative to single-pass selection (it re-retrieves and may pick a sibling). On uncovered queries, single-pass accuracy is 0 and \irr{} recovers a fraction $R$.
The net gain is
\begin{equation}
\Delta = (1-c)\,R - c\,L = (R+L)\,(c^{*} - c), \qquad c^{*} = \frac{R}{R+L}.
\label{eq:decomp}
\end{equation}
For given $R$ and $L$, \irr{} gains when coverage is below the break-even point $c^{*}$, by $(R+L)(c^{*}-c)$. $R$ and $L$ are measured after running \irr{} and differ across settings, so $c^{*}$ describes each setting rather than predicting the gain in a new one (RQ4).

\section{Experiments and Results}
\label{sec:results}

We design the experiments to answer four questions.
\textbf{RQ1:} Does \irr{} beat single-pass selection and stronger baselines, and break the ceiling of Equation~\ref{eq:ceiling}?
\textbf{RQ2:} Does the gain come from re-retrieval, or could a longer list, query expansion, or a retriever-chosen group obtain it as well?
\textbf{RQ3:} What do soft retention, the retrieved options, and scoped re-retrieval each contribute?
\textbf{RQ4:} When does \irr{} pay off?

\subsection{Datasets}

\textbf{RP2K} \cite{peng2020rp2k}\textbf{.} Each query is one shelf crop; the catalog has 2,388 products with up to three training images each (8 types, 438 brands, 451 (type, brand) groups). Type and brand labels are derived from the class names with an LLM (Gemini~3.5 Flash, text only), with brand merges confirmed manually; in an audit of 100 random products, the raw labels had the correct type for 99\% and the correct brand for 91\%, and the errors found in the audit were corrected. The metric is top-1 accuracy on 1,000 random images from the official test split; margins are calibrated on 500 development images. RP2K groups are not capped (33 have more than 15 products, up to 87).

\textbf{Amazon Reviews 2023, Electronics} \cite{hou2024bridging}\textbf{.} We build this benchmark from about 44M Electronics reviews: we keep (type, brand) groups with at least two products, take at most 15 products per group (preferring products of the same model series), and collect the photos customers attached to their reviews. A classifier on CLIP features, trained on manually labeled photos, removes 4,671 photos that do not show the product, such as accessories alone, screens, or unrelated scenes. Each query is one product, represented by its customer review photos (16,494 in total; 3.4 per product on average, at most 4); the catalog has 4,807 products with 12,279 studio images (34 types, 663 brands, 934 groups). Types come from category rules and brands from the listing's brand field; base products are identified by model strings extracted from the title and model fields by the same LLM, keeping only strings that occur verbatim, so that color and capacity variants of one model form one base product (4,353 base products). Because review photos rarely reveal color or capacity, the metric is base-product accuracy (a prediction is correct if it is the same base product as the true product). Products are split into 3,365 train, 481 dev, and 961 test products; margins are calibrated on 500 training-split products (\irr{} trains no model).

\subsection{Models, Baselines, and Statistics}

\textbf{Models.} The VLM is Qwen3-VL-8B-Instruct \cite{qwen3vl} without fine-tuning,
with greedy decoding;
query images are resized to a longest side of 768 pixels. Retrievers: DINOv2-L \cite{oquab2024dinov2} (strong; top-15 coverage 44\% on Amazon and 75\% on RP2K) and CLIP ViT-B/16 \cite{radford2021clip} (weak; 34\% and 48\%). Prompts (Appendix~\ref{app:prompts}; translated into Chinese for RP2K), $K$, and the margin grid are the same across settings.

\textbf{Baselines.} \emph{Single-pass selection} (\sps{}) shows the VLM the retriever's top $K = 15$ as options A--O and asks for one; it follows RAR \cite{liu2024rar} but shows a reference image with every option and asks for a single choice. We also run \sps{} with a longer list ($K = 50$, same 8B VLM, numbered options) and, separately, with a larger selector (Qwen3-VL-32B-Instruct, $K = 15$, same prompts and reference images). The larger selector has four times the parameters of our VLM and sees the same retrieved list; it tests whether a stronger selector can replace refinement.

Two \emph{retriever-chosen group} baselines pick a single (type, brand) group in one step, without the VLM: the group of the top-ranked item, or the group with the largest summed similarity over the top 15; they then run the same final retrieval and selection as the last level of \irr{}.

\textbf{Statistics.} The pipeline and its margin-selection rule were finalized after earlier variants had been evaluated on the Amazon dev set (with both retrievers).
Each method was run once per test set. Paired comparisons use the exact two-sided McNemar test, Holm-corrected \cite{holm1979} at $\alpha = 0.05$ within families of tests (one per comparison type and setting; Appendix~\ref{app:tests}); ``significant'' refers to these tests, and other comparisons are descriptive. Differences are computed from per-product counts, so they can differ by 0.1 from differences of the rounded accuracies. Appendix~\ref{app:tests} lists all tests; the comparisons of \irr{} with keeping only the VLM's answer outside Amazon + CLIP are listed only there (marked $^\dagger$).

\begin{table}[t]
\centering
\small
\setlength{\tabcolsep}{2.5pt}
\begin{tabular}{lrrrr}
\toprule
 & \multicolumn{2}{c}{RP2K} & \multicolumn{2}{c}{Amazon} \\
\cmidrule(lr){2-3}\cmidrule(lr){4-5}
Method & DINOv2 & CLIP & DINOv2 & CLIP \\
\midrule
Coverage@15 (ceiling of \sps{}) & 74.9 & 48.2 & 43.6 & 34.2 \\
\midrule
Retrieval top-1 (no VLM) & 34.6 & 24.3 & 18.3 & 9.7 \\
\multicolumn{5}{l}{\emph{Single pass, 8B VLM}} \\
\quad \sps{}, $K{=}15$ & 57.6 & 40.1 & 35.5 & 28.8 \\
\quad \sps{}, $K{=}50$ & 60.2 & 45.8 & 44.7 & 39.4 \\
\multicolumn{5}{l}{\emph{Retriever chooses the group, 8B VLM}} \\
\quad Top-1 item & 48.7 & 31.0 & 19.3 & 13.7 \\
\quad Summed similarity & 36.8 & 25.2 & 15.0 & 14.5 \\
\midrule
\irr{} (ours), 8B VLM & \textbf{60.3} & \textbf{50.7} & \textbf{54.2} & \textbf{55.7} \\
\midrule
\multicolumn{5}{l}{\emph{Larger VLM (32B, 4$\times$ parameters)}} \\
\quad \sps{}, $K{=}15$ & 62.3 & 42.0 & -- & 31.3 \\
\bottomrule
\end{tabular}
\caption{Accuracy (\%) of \irr{} and the baselines with a strong (DINOv2) and a weak (CLIP) retriever. RP2K: top-1 on 1,000 test images; Amazon: base-product accuracy on 961 test products. Coverage@15 is the ceiling of \sps{} with $K{=}15$ (Equation~\ref{eq:ceiling}). Bold: best method with the 8B VLM. The last row uses Qwen3-VL-32B as the single-pass selector (not run on Amazon + DINOv2, where the ceiling of any single-pass selector, 43.6\%, is below \irr{}). All tested comparisons of \irr{} with a baseline (Appendix~\ref{app:tests}) are significant, except with \sps{} ($K{=}50$) and the 32B selector on RP2K + DINOv2; the other comparisons in this table are descriptive.}
\label{tab:main}
\end{table}

\subsection{RQ1: A Weak Retriever Breaks the Single-Pass Ceiling}
\label{sec:rq1}
In the three settings with low coverage (below 50\%), \irr{} significantly beats single-pass selection, by 26.8 points on Amazon with CLIP, 18.7 with DINOv2, and 10.6 on RP2K with CLIP, and every other VLM baseline there, including a top-50 list and, where it was run, a 32B selector (Table~\ref{tab:main}).

In these three settings it also exceeds the single-pass ceiling, the top-15 coverage that bounds any single-pass selector (Equation~\ref{eq:ceiling}; Amazon: 54.2\% vs.\ 43.6\% and 55.7\% vs.\ 34.2\%; RP2K + CLIP: 50.7\% vs.\ 48.2\%), which no VLM choosing from the top 15 could exceed. A larger VLM only moves single-pass selection toward that ceiling: the 32B selector is right on more covered queries than the 8B one (Amazon + CLIP: 91.5\% vs.\ 84.2\%) but reaches only 31.3\%. With the strongest retriever (RP2K + DINOv2, 75\% coverage), \irr{} is significantly ahead of \sps{}, by 2.7 points ($p = 0.006$),
ties the top-50 list (RQ4), and is slightly behind the 32B selector (62.3\% vs.\ 60.3\%).
With \irr{}, the retriever matters less: the VLM chooses the type and brand, and in the last step the retriever only ranks the products within the kept groups.

\subsection{RQ2: The Gain Comes from VLM-Guided Re-Retrieval}
\label{sec:rq2}

\begin{figure}[t]
\centering
\includegraphics{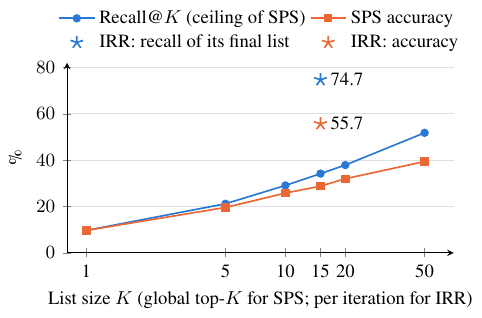}
\caption{Single-pass selection over the global top $K$ (lines) and \irr{} (stars), Amazon test + CLIP. A longer single-pass list raises the ceiling (recall@$K$) but makes the choice harder, so accuracy grows slowly. \irr{} was run once, with $K = 15$ in every iteration, and is shown at that list size: its final list holds at most 15 candidates (9.6 on average) and contains a correct item for 74.7\% of products, and its accuracy (55.7) exceeds even recall@50 (51.8). $K=1$ takes the top retrieved item without a VLM call. Lists with $K \ne 15$ label options with numbers instead of letters.}
\label{fig:kcurve}
\end{figure}

\textbf{The gain is a recall gain.} \irr{} raises the recall of the list the VLM finally chooses from in every setting: from 34.2\% to 74.7\% on Amazon + CLIP, from 43.6\% to 73.7\% on Amazon + DINOv2, from 48.2\% to 65.4\% on RP2K + CLIP, and from 74.9\% to 81.1\% on RP2K + DINOv2. On Amazon + CLIP, its final list of at most 15 candidates (9.6 on average) contains a correct product more often than the global top 50 (74.7\% vs.\ 51.8\%). Of the queries only \irr{} got right, the correct item was outside the single-pass top 15 in 281 of 298 (Amazon + CLIP), 201 of 221 (Amazon + DINOv2), 147 of 165 (RP2K + CLIP), and 38 of 59 (RP2K + DINOv2); no re-ranking of the original list could have fixed these.

\textbf{More candidates are not enough.} A longer single-pass list raises recall but makes the choice harder (Figure~\ref{fig:kcurve}): on Amazon + CLIP,
when the list contains a correct base product, the VLM's pick is correct for 84\% of products at $K=15$ but only 76\% at $K=50$. \sps{} with $K=50$ thus reaches 39.4\%, 16.2 points below \irr{}, with 1.5 times its input tokens (22.4k vs.\ 14.6k). When the correct base product is in the list, \sps{} with $K=50$ and \irr{} pick correctly about equally often (76\% vs.\ 75\%),
so the gap comes from which products are in the list, not from how well the VLM chooses among them. On Amazon + DINOv2, the top-50 list is also significantly worse (44.7\% vs.\ 54.2\%); RP2K is discussed in RQ4.

\textbf{The type and brand help far more as a scope than as query terms.} Query expansion (QE) instead adds the VLM's answered type and brand to the CLIP query embedding and retrieves from the whole catalog, either once (single-level) or at every level (multi-level; details in Appendix~\ref{app:tests}). It raises recall only from 34.2\% to about 40\% and reaches 33.0\% and 33.2\% accuracy, 22.5 to 22.7 points below \irr{} (Table~\ref{tab:ablation}).

\textbf{Who chooses the group matters.} When the retriever chooses a single (type, brand) group, accuracy falls below \sps{} in all four settings (Table~\ref{tab:main}): re-retrieval within a wrong group cannot recover the item. On Amazon + CLIP, the retriever's group contains a correct base product for only 17.6\% (top-1 item) and 19.1\% (summed similarity) of products, versus 70.2\% for the group the VLM answers.

\subsection{RQ3: What Each Component Contributes}
\label{sec:rq3}

\begin{table}[t]
\centering
\small
\setlength{\tabcolsep}{4pt}
\begin{tabular}{lrrr}
\toprule
Variant & Recall & Acc. & $\Delta$ \\
\midrule
\irr{} (full) & 74.7 & 55.7 & -- \\
\midrule
\multicolumn{4}{l}{\emph{Soft retention: keep only the VLM's answer}} \\
\quad at both steps & 70.1 & 52.1 & $-3.5^{*}$ \\
\quad at the brand step & 70.2 & 52.1 & $-3.5^{*}$ \\
\quad at the type step & 73.6 & 54.4 & $-1.2^{*}$ \\
\multicolumn{4}{l}{\emph{Soft retention: keep a fixed number of brands}} \\
\quad 2 brands & 73.4 & 55.2 & $-0.5$ \\
\quad 3 brands & 69.9 & 52.9 & $-2.8$ \\
\quad 5 brands & 61.6 & 48.0 & $-7.7^{*}$ \\
\quad 10 brands & 45.8 & 36.9 & $-18.7^{*}$ \\
\multicolumn{4}{l}{\emph{Retrieved options: replaced by the full label lists}} \\
\quad keep only the answer & 66.0 & 48.5 & $-7.2^{*}$ \\
\multicolumn{4}{l}{\emph{Scoped re-retrieval: replaced by query expansion}} \\
\quad single-level & 40.6 & 33.0 & $-22.7^{*}$ \\
\quad multi-level & 40.1 & 33.2 & $-22.5^{*}$ \\
\midrule
Oracle: correct group given & 100.0 & 70.0 & $+14.4$ \\
\bottomrule
\end{tabular}
\caption{Ablations on Amazon test + CLIP (961 products, \%). Each variant removes or replaces one component of \irr{} and leaves everything else unchanged. Keeping only the answer at the type (brand) step removes type (brand) retention; a fixed number of brands replaces the calibrated brand margin (keeping 1 brand is the brand-step row above); without retrieved options, the VLM names the type from all types and then the brand from all brands of that type (the prompts of the NOTA fallback) and keeps only its answer; query expansion adds the VLM's answered type and brand to the query and retrieves from the whole catalog instead of within the kept groups. Recall: the final list contains a correct base product. Acc.: base-product accuracy. $\Delta$: change in accuracy (points); $^{*}$: significantly below \irr{} (exact McNemar, Holm-corrected; Appendix~\ref{app:tests}). Oracle: final retrieval and selection within the correct (type, brand) group (Amazon groups have at most 15 products).}
\label{tab:ablation}
\end{table}

\textbf{Both soft retention and scoped re-retrieval matter.} Table~\ref{tab:ablation} removes or replaces one component at a time on Amazon + CLIP. Keeping only the VLM's answer, at both steps or at the brand step alone, lowers accuracy by 3.5 points. Retention helps most where runner-up options often hold the correct group: it raises the share of products whose correct group is kept by 31.6 (DINOv2) and 20.5 (CLIP) points on RP2K, where keeping only the answer costs 11.9 and 6.5 points, but by only 7.0 and 6.6 points on Amazon, where it costs 1.2 (not significant) and 3.5 points (Appendix~\ref{app:tests}). Type retention adds 1.2 points on top of brand retention, but only together with it: keeping one brand gives 52.1\% with or without type retention.
The calibrated margin is the most accurate retention rule we tested, ahead of all five fixed numbers of brands (significantly so for 1, 5, and 10). Keeping 1 brand loses the correct group too often (kept for 70.2\% of products, vs.\ 76.7\% with the margin; $-3.5$ points). Keeping 3, 5, or 10 keeps it more often (78.4--82.7\%) but costs 2.8, 7.7, and 18.7 points: products of wrong brands push the correct one out of the 15 final slots (recall 69.9\%, 61.6\%, and 45.8\%, vs.\ 74.7\%). Only 2 brands comes close (55.2\%), and it keeps about 2 groups where the margin keeps 1.49, filling 12.3 instead of 9.6 of the 15 slots: the margin keeps a second group only when its log-probability is close to the answer's, and it is chosen on calibration data rather than by trying numbers on the test set. Replacing the scoped re-retrieval by query expansion costs the most ($-22.7$ and $-22.5$; RQ2).

\textbf{Retrieved options help, but the scope matters more.} If the VLM instead names the type from all 34 types and then the brand from all brands of that type, keeping only its answer, accuracy is 48.5\%, 3.6 points below keeping only the answer among retrieved options ($p < 0.001$; A-AC8 in Appendix~\ref{app:tests}): the type is named about as often (90.4\% vs.\ 90.2\%), but the correct group less often (66.0\% vs.\ 70.1\%). It is still 19.7 points above \sps{}, so most of the gain comes from retrieving within the group the VLM chose; the retrieved options and soft retention each add about 3.5 points.

\textbf{Retention pays off where it keeps more than one group.} On Amazon + CLIP, \irr{} keeps a single group for 718 of the 961 products and then predicts exactly as keeping only the answered brand does. The whole difference comes from the other 243 products, on which \irr{} is right for 34.6\% vs.\ 20.6\%, because its final list contains a correct base product for 50.2\% vs.\ 32.5\% of them.

\begin{figure}[t]
\centering
\includegraphics[width=\columnwidth]{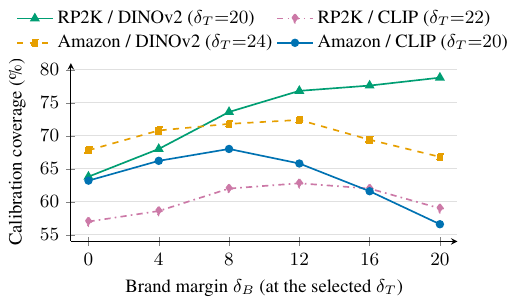}
\caption{Calibration coverage (correct item in the final list; 500 queries per setting) vs.\ the brand margin $\delta_B$, at each setting's selected $\delta_T$. The selected $\delta_B$ is the maximum of each curve.}
\label{fig:margin}
\end{figure}

\textbf{How much to keep must be calibrated.} As the brand margin grows, the correct group is kept more often but more groups compete for the 15 final slots, so coverage first rises and, in three settings, then falls (Figure~\ref{fig:margin}). The peak lies at $\delta_B = 8$ on Amazon + CLIP, at 12 on Amazon + DINOv2 and RP2K + CLIP, and at the grid edge (20) on RP2K + DINOv2, where a wider grid might have chosen more. On the test sets, the selected margins keep 1.49 to 4.50 groups per product on average across the four settings, so no single fixed number of brands fits them all, whereas the margin is calibrated for each setting and adapts to each query. Test coverage exceeded calibration coverage in all four settings (by 1.3 to 6.7 points).

\textbf{Headroom.} Given the correct group, accuracy reaches 70.0\%: 14.4 points are lost to group errors (13.8 to missing the correct group), and the remaining 30\% are wrong picks among same-group siblings.

\subsection{RQ4: When to Use \irr{}}
\label{sec:rq4}

\begin{table}[t]
\centering
\small
\begin{tabular}{lrrrrr}
\toprule
Setting & $L$ & $R$ & $1-c$ & $c^{*}$ & $\Delta$ \\
\midrule
RP2K + DINOv2 & 1.5 & 15.1 & 25\% & 91.2\% & +2.7 \\
RP2K + CLIP & 8.5 & 28.4 & 52\% & 76.9\% & +10.6 \\
Amazon + DINOv2 & 5.0 & 37.1 & 56\% & 88.1\% & +18.7 \\
Amazon + CLIP & 7.0 & 44.5 & 66\% & 86.4\% & +26.8 \\
\bottomrule
\end{tabular}
\caption{Decomposition of the gain $\Delta$ of \irr{} over \sps{} (Equation~\ref{eq:decomp}), test sets. $L$: \sps{} minus \irr{} accuracy on covered queries (points). $R$: \irr{} accuracy on uncovered queries (\%). $c^{*}$: break-even coverage. Amazon splits by whether the base product is in the top 15.}
\label{tab:decomp}
\end{table}

Table~\ref{tab:decomp} decomposes the gain. \irr{} loses 1.5 to 8.5 points on covered queries and recovers 15\% to 45\% of uncovered ones, so the break-even coverage $c^{*} = R/(R+L)$ lies between 77\% and 91\%, above every observed coverage (34\% to 75\%). In our settings,
the gain grows with the distance below break-even: 26.8 points at 34\% coverage (Amazon + CLIP), but only 2.7 at 75\% (RP2K + DINOv2), where coverage is closest to $c^{*}$. On Amazon,
CLIP raises both the uncovered share $1-c$ (56\% to 66\%) and $R$ (37\% to 45\%), so the recovery term $(1-c)R$ of Equation~\ref{eq:decomp} grows from 20.9 to 29.2 points while the loss term $cL$ stays near 2, hence the larger gain.

\textbf{The lower the coverage, the larger the advantage over a longer list.}
The simplest alternative to \irr{} is a longer single-pass list, which also raises recall. The advantage of \irr{} over the top-50 list grows as coverage falls: $+0.1$, $+4.9$, $+9.5$, and $+16.2$ points at a coverage of 75\%, 48\%, 44\%, and 34\%. On RP2K + DINOv2, the top-50 list needs 1.8 times the input tokens of \irr{} (14.3k vs.\ 8.1k) to tie it (60.2\% vs.\ 60.3\%), and the 32B selector is 2.0 points ahead ($p = 0.31$). On RP2K + CLIP, \irr{} is significantly ahead of the top-50 list.

\textbf{Cost.} \irr{} needs 3.3 to 3.8 VLM calls per query instead of 1, including the type and brand fallbacks (Appendix~\ref{app:prompts}), and about twice the input of \sps{} with $K = 15$ (14.6k vs.\ 7.7k tokens per product on Amazon + CLIP). A top-50 list costs more (22.4k) and is still 16.2 points less accurate. Measured end to end on one A100 GPU (200 test queries, batch size 1; Appendix~\ref{app:latency}), the median latency per query is 2.2\,s for \sps{}, 5.1\,s for \irr{}, 5.5\,s for the top-50 list, and 4.6\,s for the 32B selector. \irr{} thus takes 2.3 times as long as \sps{} with the same VLM, less than the top-50 list, and about as long as the 32B selector, which has four times the parameters and is 24.3 points less accurate.

\section{Conclusion}
Iterative retrieval refinement is a loop in which a VLM's decision at each level of a catalog hierarchy changes \emph{where} the system retrieves next, until the VLM picks the product. Instantiated with type, brand, and product, it closes the gap between a weak and a strong retriever for product identification on Amazon (CLIP vs.\ DINOv2: 55.7\% vs.\ 54.2\%) and nearly halves it on RP2K (from 17.5 to 9.6 points). Its gain is a recall gain that a larger VLM selecting from the same list cannot provide, and keeping further types or brands only when their log-probability is close to the answer's, with margins calibrated end to end, beats committing to one option in three of the four settings and is the most accurate retention rule we tested, keeping fewer groups than the best fixed number of brands.
In our settings, the gain tracks coverage: it is large (+10.6 to +26.8 points) when the retriever covers less than half of the queries, as for the customer photos in our Amazon benchmark, and 2.7 points in the setting closest to break-even, where a longer list or a larger VLM does as well.
We evaluated one hierarchy (type, brand, product) on catalogs of a few thousand products from one Amazon category and one retail shelf dataset, running each method once, and ran the ablations other than soft retention only on Amazon + CLIP; larger catalogs, other hierarchies, and other depths remain to be tested.

\bibliography{refs}

\appendix

\section{Prompts}
\label{app:prompts}

Amazon prompts (RP2K: same structure in Chinese). \texttt{\{intro\}} reads ``The \{count\} images above are photos of one consumer electronics product, taken by a customer.'' Every prompt ends with ``Reply with exactly these two lines: Answer: $\langle$option letter$\rangle$ Confidence: $\langle$0--100, your probability that the answer is correct$\rangle$'', except the fallbacks, which ask for a type or brand from the list. The verbal confidence is not used; soft retention uses the log-probabilities of the option letters, read from the 20 most likely tokens where the letter is written; a letter outside them is not kept.

\textbf{Type step (level 1).} \{intro\} What type of product is it? The options below come from the most similar catalog products, each with a catalog image of the most similar product of that type. If none of them is right, choose the last option, ``None of the above''.

\textbf{Type fallback.} \{intro\} What type of product is it? Choose exactly one type from this catalog list: \{types\}.

\textbf{Brand step (level 2).} \{intro\} The product is a \{type\}. Which brand is it? The options below come from the most similar catalog products, each with a catalog image of the most similar product of that brand. If none of them is right, choose the last option, ``None of the above''.

\textbf{Brand fallback.} \{intro\} The product is a \{type\}. Which brand is it? Choose exactly one brand from this catalog list: \{brands\}.

With several kept types, the sentence naming the type is omitted, brand options read ``brand (type)'', and the fallback lists the brands of all kept types. On RP2K, the type options carry a short description of each type; ``others'' (a single RP2K class that serves as a catch-all type without brands) is the final prediction if answered and is dropped if only kept, and a query whose correct answer is ``others'' counts as covered in calibration if ``others'' is predicted. A fallback brand outside the list is matched against all brands except RP2K's ``no brand'', which is not a brand.

\textbf{Final selection (level 3) and \sps{}.} \{intro\} Below are catalog candidates, each with its title and a catalog image. Which candidate is the product in the customer photo(s)?

The brand fallback (asked when ``None of the above'' is kept) runs for 43--58\% of queries; on Amazon + CLIP, the correct brand was indeed missing from the retrieved options for 73\% of the queries that triggered it. The type fallback runs for 19--47\% of queries.

\section{Statistical Tests}
\label{app:tests}

IDs in Table~\ref{tab:tests}: M: \irr{} vs.\ keeping only the answered option (\texttt{1}: both steps, \texttt{2}: brand step) and vs.\ \sps{} with $K = 15$ (\texttt{3}); B: other baselines (\texttt{1}: \sps{} with $K = 50$, \texttt{2}: the 32B selector, \texttt{3}/\texttt{4}: retriever-chosen groups); A: ablations (RQ3); F: the $2 \times 2$ of retention at the two steps; R: \irr{} with the two retrievers. Suffixes: A/R = Amazon/RP2K, C/D = CLIP/DINOv2; each letter and suffix is one family, and a missing number is a comparison not run in that setting. $b/c$: queries only the first / only the second method got right. Descriptive comparisons are not listed; $^\dagger$: reported only here.

\begin{table}[t]
\centering
\small
\setlength{\tabcolsep}{2.5pt}
\begin{tabular}{lrrrrrr}
\toprule
Method & Calls & Tokens & Median & P25--P75 & P90 & Ratio \\
\midrule
\sps{}, $K{=}15$ & 1 & 7.7k & 2.2 & 2.1--2.4 & 2.5 & 1.0 \\
\sps{}, $K{=}50$ & 1 & 22.4k & 5.5 & 5.1--5.9 & 6.3 & 2.5 \\
\irr{} & 3.4 & 14.8k & 5.1 & 4.3--5.7 & 6.4 & 2.3 \\
\sps{} 32B, $K{=}15$ & 1 & 7.7k & 4.6 & 4.3--4.9 & 5.3 & 2.1 \\
\bottomrule
\end{tabular}
\caption{End-to-end latency per query (seconds) on 200 Amazon + CLIP test products. Calls and input tokens are means over the same products (\irr{}: 14.8k here vs.\ 14.6k on the full test set). Ratio: median latency relative to \sps{} with $K = 15$. The first three rows use the 8B VLM.}
\label{tab:latency}
\end{table}

\begin{table*}[t]
\centering
\small
\setlength{\tabcolsep}{4pt}
\begin{tabular}{lllrrr}
\toprule
ID & Setting & vs. & Acc. & $b/c$ & $p_{\text{Holm}}$ \\
\midrule
M-AC1 & Amazon / CLIP & Keep 1 at both steps & 55.7 / 52.1 & 50/16 & $3\!\times\!10^{-5}$ \\
M-AC2 & Amazon / CLIP & Keep 1 brand & 55.7 / 52.1 & 45/11 & $1\!\times\!10^{-5}$ \\
M-AC3 & Amazon / CLIP & \sps{}, $K{=}15$ & 55.7 / 28.8 & 298/40 & $2\!\times\!10^{-49}$ \\
B-AC1 & Amazon / CLIP & \sps{}, $K{=}50$ & 55.7 / 39.4 & 218/62 & $2\!\times\!10^{-21}$ \\
B-AC2 & Amazon / CLIP & \sps{} 32B, $K{=}15$ & 55.7 / 31.3 & 288/54 & $2\!\times\!10^{-39}$ \\
B-AC3 & Amazon / CLIP & Retr.\ group (top-1) & 55.7 / 13.7 & 409/6 & $7\!\times\!10^{-112}$ \\
B-AC4 & Amazon / CLIP & Retr.\ group (sum) & 55.7 / 14.5 & 411/15 & $6\!\times\!10^{-101}$ \\
A-AC1 & Amazon / CLIP & Keep 5 brands & 55.7 / 48.0 & 119/45 & $4\!\times\!10^{-8}$ \\
A-AC2 & Amazon / CLIP & Keep 10 brands & 55.7 / 36.9 & 224/44 & $3\!\times\!10^{-29}$ \\
A-AC3 & Amazon / CLIP & Single-level QE & 55.7 / 33.0 & 261/43 & $3\!\times\!10^{-38}$ \\
A-AC4 & Amazon / CLIP & Multi-level QE & 55.7 / 33.2 & 257/41 & $2\!\times\!10^{-38}$ \\
A-AC5 & Amazon / CLIP & Keep 2 brands & 55.7 / 55.2 & 42/37 & 1.0 \\
A-AC6 & Amazon / CLIP & Keep 3 brands & 55.7 / 52.9 & 71/44 & 0.051 \\
A-AC7 & Amazon / CLIP & No retrieved options & 55.7 / 48.5 & 84/15 & $6\!\times\!10^{-12}$ \\
A-AC8 & Amazon / CLIP & Keep 1 at both vs.\ no retrieved options & 52.1 / 48.5 & 57/22 & $5\!\times\!10^{-4}$ \\
A-AC9 & Amazon / CLIP & Keep 2 brands vs.\ keep 1 at both & 55.2 / 52.1 & 78/49 & 0.051 \\
A-AC10 & Amazon / CLIP & Keep 3 brands vs.\ keep 1 at both & 52.9 / 52.1 & 77/70 & 1.0 \\
F-AC1 & Amazon / CLIP & Keep 1 type vs.\ keep 1 at both & 54.4 / 52.1 & 33/11 & 0.003 \\
F-AC2 & Amazon / CLIP & Keep 1 type & 55.7 / 54.4 & 18/6 & 0.02 \\
\midrule
M-AD1$^\dagger$ & Amazon / DINOv2 & Keep 1 at both steps & 54.2 / 53.0 & 40/28 & 0.18 \\
M-AD2$^\dagger$ & Amazon / DINOv2 & Keep 1 brand & 54.2 / 52.7 & 39/24 & 0.15 \\
M-AD3 & Amazon / DINOv2 & \sps{}, $K{=}15$ & 54.2 / 35.5 & 221/41 & $2\!\times\!10^{-30}$ \\
B-AD1 & Amazon / DINOv2 & \sps{}, $K{=}50$ & 54.2 / 44.7 & 151/60 & $3\!\times\!10^{-10}$ \\
B-AD3 & Amazon / DINOv2 & Retr.\ group (top-1) & 54.2 / 19.3 & 348/12 & $1\!\times\!10^{-86}$ \\
B-AD4 & Amazon / DINOv2 & Retr.\ group (sum) & 54.2 / 15.0 & 388/11 & $4\!\times\!10^{-99}$ \\
\midrule
R-A1 & Amazon & \irr{} with DINOv2 & 55.7 / 54.2 & 85/71 & 0.30 \\
\midrule
M-RD1$^\dagger$ & RP2K / DINOv2 & Keep 1 at both steps & 60.3 / 48.4 & 152/33 & $6\!\times\!10^{-19}$ \\
M-RD2$^\dagger$ & RP2K / DINOv2 & Keep 1 brand & 60.3 / 51.9 & 120/36 & $2\!\times\!10^{-11}$ \\
M-RD3 & RP2K / DINOv2 & \sps{}, $K{=}15$ & 60.3 / 57.6 & 59/32 & 0.006 \\
B-RD1 & RP2K / DINOv2 & \sps{}, $K{=}50$ & 60.3 / 60.2 & 65/64 & 1.0 \\
B-RD2 & RP2K / DINOv2 & \sps{} 32B, $K{=}15$ & 60.3 / 62.3 & 79/99 & 0.31 \\
B-RD3 & RP2K / DINOv2 & Retr.\ group (top-1) & 60.3 / 48.7 & 175/59 & $5\!\times\!10^{-14}$ \\
B-RD4 & RP2K / DINOv2 & Retr.\ group (sum) & 60.3 / 36.8 & 279/44 & $2\!\times\!10^{-42}$ \\
\midrule
M-RC1$^\dagger$ & RP2K / CLIP & Keep 1 at both steps & 50.7 / 44.2 & 98/33 & $2\!\times\!10^{-8}$ \\
M-RC2$^\dagger$ & RP2K / CLIP & Keep 1 brand & 50.7 / 46.6 & 64/23 & $1\!\times\!10^{-5}$ \\
M-RC3 & RP2K / CLIP & \sps{}, $K{=}15$ & 50.7 / 40.1 & 165/59 & $3\!\times\!10^{-12}$ \\
B-RC1 & RP2K / CLIP & \sps{}, $K{=}50$ & 50.7 / 45.8 & 128/79 & $8\!\times\!10^{-4}$ \\
B-RC2 & RP2K / CLIP & \sps{} 32B, $K{=}15$ & 50.7 / 42.0 & 169/82 & $8\!\times\!10^{-8}$ \\
B-RC3 & RP2K / CLIP & Retr.\ group (top-1) & 50.7 / 31.0 & 226/29 & $2\!\times\!10^{-38}$ \\
B-RC4 & RP2K / CLIP & Retr.\ group (sum) & 50.7 / 25.2 & 286/31 & $3\!\times\!10^{-52}$ \\
\bottomrule
\end{tabular}
\caption{Statistical tests (exact McNemar, Holm-corrected within each family). Accuracy in \%, first / second method; the first is \irr{} (with CLIP in R-A1) except in F-AC1, A-AC8, A-AC9, and A-AC10.}
\label{tab:tests}
\end{table*}

Identical VLM queries (same prompt, options, and images; greedy decoding) were answered once and reused across methods and runs. For 12 Amazon + CLIP test products whose records were lost in a file-synchronization failure, the resumed run reproduced the original results exactly. QE replaces the CLIP embedding $v$ of each review photo by $\tilde v = \mathrm{norm}(v + \lambda\, t)$, where $t$ is the CLIP text embedding of a template filled with the answered type or brand (e.g., ``a photo of a \{brand\} product.''), and retrieves from the whole catalog. Single-level QE adds the answered (type, brand) group and runs \sps{} on the new top 15; multi-level QE follows \irr{} level by level, adding the answered type to the level-2 query and the answered group to the final one. QE parameters were selected on the calibration set from $\lambda \in \{0, 0.1, 0.2, 0.3, 0.5, 0.75, 1, 1.5, 2, 3, 4\}$: single-level, template and $\lambda = 2.0$ by recall@15; multi-level, $\lambda_1 = 0.2$ by how often the correct group appears among the brand options and $\lambda_2 = 1.5$ by recall@15.

\section{Latency}
\label{app:latency}

We timed 200 Amazon + CLIP test products, drawn at random with a fixed seed, on one NVIDIA A100-SXM4-80GB GPU (PyTorch 2.14, Transformers 5.26, CUDA 13.0), with bf16 weights, batch size 1, greedy decoding, and no reuse of earlier answers. The time per query runs from the query photos to the final answer: CLIP encoding of the photos, scoring against the whole catalog, loading images, building prompts, and all VLM calls; catalog embeddings are computed offline and not counted. Retrieval takes 0.07\,s per query. Each phase starts with three warm-up queries, and the order of the three 8B methods is shuffled per query. On these queries, the predictions match those of the main runs for 90.5\% (\irr{}) to 97\% (\sps{}) of products; bf16 greedy decoding is not fully deterministic across hardware and software versions, but accuracy on these products differs from the main runs by at most two products per method.

As shown in Table~\ref{tab:latency}, \irr{} is slower than \sps{} with $K = 15$ on all 200 products; the per-product ratio has a median of 2.3 and lies between 1.7 and 3.0 for 80\% of them. Its latency grows by about 1\,s per VLM call, from a median of 3.7\,s with two calls to 6.8\,s with five. Against the 32B selector, \irr{} is faster on 36\% of products, and the per-product ratio has a median of 1.1. For 9 of the 200 products, the 32B selector took 12 to 13\,s, so we report medians.

\end{document}